\documentclass[%
 aip,
 amsmath,amssymb,
 reprint,%
]{revtex4-1}

\usepackage[dvipsnames]{xcolor}
\usepackage[normalem]{ulem}
\usepackage{esvect} 
\usepackage{multirow}
\usepackage{amsmath}
\usepackage{booktabs}

\usepackage{graphicx}
\usepackage{dcolumn}
\usepackage{bm}

\usepackage[utf8]{inputenc}
\usepackage[T1]{fontenc}
\usepackage{mathptmx}
\usepackage{etoolbox}

\begin{document}

\title{Topologically induced paraxial spin Hall effect of light for information loading and retrieval} 

\author{Jenna Epstein}
\affiliation{School of Physics, University of the Witwatersrand, Johannesburg, SA}
\author{Kelsey Everts}
\affiliation{School of Physics, University of the Witwatersrand, Johannesburg, SA}
\author{Angela Dudley}
\affiliation{School of Physics, University of the Witwatersrand, Johannesburg, SA}
\author{Kayn A. Forbes}
\email{K.Forbes@uea.ac.uk}
\affiliation{School of Chemistry, University of East Anglia, Norwich Research Park, UK}
\author{Andrew Forbes}
\affiliation{School of Physics, University of the Witwatersrand, Johannesburg, SA}
\author{Isaac Nape}
\email{isaac.nape@wits.ac.za}%
\affiliation{School of Physics, University of the Witwatersrand, Johannesburg, SA}
\affiliation{Machine Intelligence and Neural Discovery Institute, University of the Witwatersrand, Johannesburg 2000, South Africa}

\date{\today}

\begin{abstract}
Topologically driven optical spin and orbital Hall effects, recently reported in the paraxial regime, enable the spatial separation of light according to its spin and orbital angular momentum content, reflecting its chiral features. These effects mirror the principle of spin-dependent transport and separation in electronic systems. Here, we demonstrate  that the Pancharatnam topological index can be used to harness spin and orbital Hall effects in paraxial light beams for loading and retrieving digital information. By varying the Pancharatnam topological index and polarisation preparation while keeping the input radial envelope fixed, we construct a six-symbol alphabet. Within each preparation, opposite winding signs have identical input-plane spin/polarisation distributions but evolve into distinguishable radial circular-polarisation intensity signatures upon propagation. The encoded information (in the loading stage) is then retrieved from circular-polarisation intensities in central and outer radial regions, without requiring interferometric phase reconstruction or full-state tomography. We scale this scheme by arranging the topological modes into lattices of $N\times N$ sites, enabling $6^{N^2}$ configurations. This approach establishes chiral optical modulation as a platform for information encoding, with potential applications in sensing and computing.
\end{abstract}


\maketitle 
\section{Introduction}

Structured light \cite{forbes2021structured, forbes2025progress} has made topology an accessible resource in optics, enabling a rich tapestry of field structures through control of optical amplitude, phase, and polarisation. These structures span chiral beams with tunable topology \cite{mayer2024chiral, habibovic2024emerging}, topological skyrmionic textures \cite{tsesses2018optical} in two-dimensional transverse planes to knots (and links) \cite{larocque2018reconstructing, dennis2010isolated, zhou2026spatiotemporally} and topological hopfions \cite{ehrmanntraut2023optical, sugic2021particle,shen2024optical} to name a few. This exciting area of research has provided a platform for exploring topological phenomena in classical and quantum light, while enabling  opportunities to use topology as a controllable degree of freedom for information processing. 

Crucially, light’s spin and orbital angular momentum (SAM and OAM), associated with polarisation and spatial phase structure \cite{bliokh2015transverse}, are central to most of these topological states of light. Their interplay can give rise to spin–orbit interactions, through which the polarisation and spatial evolution of a field become coupled \cite{bliokh2015spin} in a non-trivial way. In this setting, geometric (Pancharatnam-Berry) phases play a central role, translating variations in polarisation, spatial profiles or propagation direction into spin (or orbit) dependent phase gradients and spatial shifts \cite{cohen2019geometric, bliokh2008coriolis} resulting in optical hall effects \cite{bliokh2014conservation, fu2019spin}. This is analogous to spin-dependent separation in atomic \cite{machluf2013coherent} and electronic \cite{kohda2012spin} systems, where particles are spatially separated according to their spin through magnetic-field gradients or effective fields arising from intrinsic spin–orbit coupling. However, the field gradients need not be external, such as the quantum spin Hall effect, enabling spin-dependent transport without an external magnetic field \cite{bernevig2006quantum}. Such control also underpins spin Hall-based schemes for writing binary information into magnetic states, which can subsequently be read out electrically \cite{liu2012spin}. Similarly, optical spin Hall effects are beginning to show utility in information processing, e.g., now serving as an enabling tool for programmable photonic logic circuits \cite{jiang2024photonic}.

However, these realisations depend on engineered light–matter interactions, and were for a long time also believed to be pronounced in the nonparaxial regime \cite{bliokh2015spin, wu2024controllable, forbes2026vortex}. Interestingly, recent work demonstrated that the intrinsic Pancharatnam topology (PT) of a paraxial radially-polarised beam (which has zero spin and optical chirality to begin with) enables their separation upon free-space propagation~\cite{Mkhumbuza2026chirality}. This established a new physical mechanism of spin-orbit interaction of light, but leaves its use in applications unexplored. This fits in well with already established vectorial optical fields that are used for multilevel communication alphabets and polarisation-resolved decoding~\cite{rosales2018review}. Examples include encoding through spatial-polarisation non-separability~\cite{milione2015using}, high-base vector-beam alphabets~\cite{zhao2015}, and spatial polarisation differential phase-shift keying with readout of relative component phases \cite{zhu2021}. However none have exploited optical spin hall effects directly in the encoding or decoding schemes.

  \begin{figure*}
        \centering\includegraphics[width =0.95\linewidth]{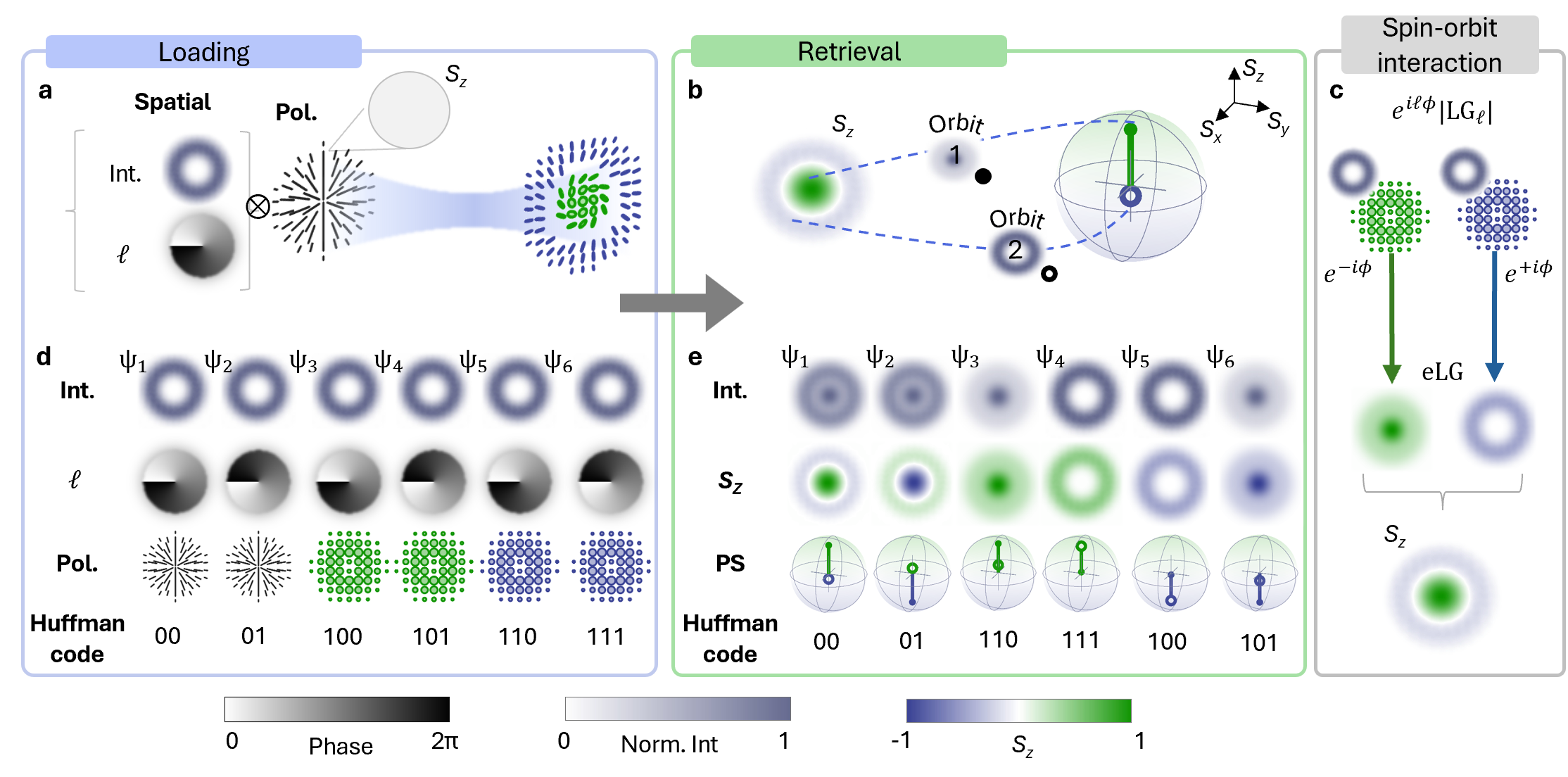}
        \caption{\textbf{Concept of topology driven chiral loading and retrieval protocol.}  \textbf{(a)} A beam with tunable PT topological phase ($\ell \phi$) and polarisation texture is initially prepared. At the creation plane ($z=0$) the field has the amplitude of an $LG_{\ell}$ mode and zero spin/chiral density ($S_z\sim0$). Upon propagation ($z=0.6z_R$), the paraxial spin-hall effect is observed, resulting in local spin/chiral density accumulation (or equivalently separation), ($|S_z|>0$). Blue (green) ellipses denote left (right) polarisation states. \textbf{(b)} The induced spins dominate specific orbital regions (central or radial). By filtering the spin components within these regions, we obtain an orbit-dependent spin value that can be mapped onto the  Poincaré sphere (PS), i.e.,  $(S^{orb.}_z, S^{rad}_z)$. The solid circle denotes the central orbital while the unfilled circle denotes the radial outer orbital.  \textbf{(c)} The beam before propagation has an LG intensity profile. With an external polarisation dependent OAM applied, the beam profile changes to the characteristic eLG profiles. This illustrates orbit and spin dependent amplitude redistribution depending on the PT index $\ell$ and spin dependent OAM transfer resulting in amplitude change on propagation. \textbf{(d)} Intensity profiles of the beams at the creation plane.  Selected configurations of the   polarisation texture shaping parameters $(a,b)$ and  the PT index $\ell \in(1, -1)$ are shown for encoding/loading our chiral alphabet, constituting 6 possible states. The assigned binary codewords for each symbol in the loading and retrieval steps are shown below each mode and can be generated using a Huffman prefix code. \textbf{(e)} Upon propagation the selected chiral modes change in intensity and  the spin chiral density ($S_z$) accumulates. Each output/retrieved mode shows a unique spin configuration, that changes radially, and can therefore be extracted for each orbital region.  The spin content  of these orbital regions, is mapped to the Poincaré sphere ($S^{orb}_z$) so that the spin mappings form a unique code word -- each encoded PT and spin texture, maps onto a unique orbit dependent spin configuration.} 
        \label{fig:concept}
    \end{figure*}

In this work, we exploit the paraxial spin-hall effect of light and show that it can be used to load and retrieve information mapped into the chirality of light. Our approach harnesses topology induced symmetry breaking in vectorial fields resulting in amplitude redistribution that we show can be controlled by the spin  configuration and Pancharatnam topology (PT) of our light fields. During loading, we vary the PT index and polarisation texture of a beam (with fixed spatial amplitude) to construct an encoding alphabet. Thereafter in the retrieval stage, the inherent spin Hall  and orbit dependent amplitude redistribution  cause optical (spin and OAM) angular momentum  separation  allowing us to distinguish the encoded states by their output radially dependent spin configurations. Therefore, the PT index and polarisation texture information (at the loading stage) maps into distinct radial orbitals carrying unique spin signatures that can be used in the retrieval stage for decoding. Furthermore we show that these configurations can be used to form a six-symbol digital alphabet, by way of example, enabling  loading/encoding and retrieval/decoding. We then scale the scheme through spatial division multiplexing by arranging these topological modes into lattices of $N$ by  $N$ sites (each encoding 6 symbols)  therefore enabling $6^{(N^2)}$ configurations allowing us to increase the information capacity of the scheme. This work connects the topological features of light with optical chirality for information processing, enabling the digitisation of chiral optical features with potential applications in digital chiral sensing and optical computing.

\section{Concept and Theory}
\subsection{Spin-dependent topology and chiral information}  

Our approach exploits the paraxial optical spin-Hall effect \cite{Mkhumbuza2026chirality}, in which the interplay between the intrinsic spin and orbital angular momentum of chiral light generates nontrivial spin configurations for storing information. We tailor these configurations through the polarisation, spatial structure and associated topology of the field, producing distinct signatures that can be digitised. This topology-driven effect is reminiscent of spin-dependent transport in electronic systems \cite{machluf2013coherent}, with the phase structure of the field components playing a role analogous to an external gradient field. In the following, we unpack this mechanism and show how it enables the loading and retrieval of information in chiral light beams.
Figure \ref{fig:concept} illustrates this concept, using the topologically driven spin interaction of chiral paraxial light. In this scenario a light beam is initially encoded with the field profile
    \begin{equation}
          \textbf{E} = \underbrace{e^{i\ell\phi}|\text{LG}_\ell(\bar{r})|}_{\text{spatial}}\underbrace{\left(ae^{-i\phi}\mathbf{\hat{e_R}}+be^{i\phi}\mathbf{\hat{e_L}}\right) }_\text{pol.}, 
          \label{eq:parameterised}
    \end{equation} 
where $\bar{r} \equiv (r, \phi)$ denotes the polar coordinates. The field comprises a common spatial amplitude and factorisable global phase, together with an independent internal polarisation structure as shown in Fig. \ref{fig:concept} (a). The parameters $a$ and $b$ set the relative weights of the right- ($\mathbf{\hat{e_R}}$) and left-circularly ($\mathbf{\hat{e_R}}$) polarised states, controlling the local polarisation configuration, while their relative azimuthal phase determines the polarisation order when both components are present.  It is assumed that $a$ and $b$ satisfy the normalisation condition, $a^2+b^2 =1$. Independently, the common spatial factor carries the radial amplitude $|\text{LG}_\ell(\bar r)|$ and a phase winding indexed by $\ell$, without altering the relative phase between the polarisation components. 

This common winding $\ell$ is the Pancharatnam (PT) charge, which combines with the internal, polarisation-dependent windings of $-1$ and $+1$, giving local polarisation-dependent component charges of $m_R = \ell-1$ and $m_L= \ell+1$ for the right and left circular polarisations, respectively. The resulting phase structure can therefore be characterised through a local Pancharatnam phase relative to a chosen reference polarisation or, in the scalar limit, through the phase singularity of the surviving component. For our chosen values of $a$, $b$ and $\ell$, the relative local Pancharatnam phase is given by

\begin{equation}
\Phi_\ell(\phi)
=
\ell\phi+
\arg\!\left[\cos\phi-i\langle\sigma_z\rangle\sin\phi\right],
\label{eq:PT_phase}
\end{equation}

with the associated topological charge
\begin{align}
  \frac{1}{2\pi}\oint \nabla \Phi_\ell(\phi)\cdot d\bar{\ell} 
    = \begin{cases}
        (\ell-1) , & (a,b)=(1,0),\\
        (\ell+1), & (a,b)=(0,1),\\[2pt]
        \ell , &  a \ = \ b.
    \end{cases}
    \label{eq:PT_charge}
 \end{align}

As can be seen in \eqref{eq:PT_phase} and \eqref{eq:PT_charge}, the local PT topological charge depends on both OAM ($\ell$) and longitudinal spin ($\langle \sigma_z\rangle  = a^2 - b^2$); for scalar fields $a=0$ or $b=0$, the spin is $\langle \sigma_z\rangle  = \pm1$, yielding charges $\ell \pm 1$; for equal-weight vector fields $(a=b)$, the spin vanishes and the charge reduces to $\ell$. 

To see the impact of the topology on the spin-configuration, the field needs to be propagated. In Fig. \ref{fig:concept} (a) the local spin/chiral density is shown to be zero ($S_z=0$) at the $z=0$ plane, measured through the $S_z=I_R-I_L$ (third Stokes parameter, \cite{forbes2026twisted}), where $I_{R,L}$ denote the right and left circ. polarisation intensity profiles. However, the distinct azimuthal phases of the circular components marked by charges $\ell\pm1$, respectively,  produce different radial intensity profiles upon propagation, generating spatial spin separation -- a signature of the paraxial spin hall effect. It can also be quantified  through, $S_z$,  as shown in Fig. \ref{fig:concept} (b), therefore revealing the imbalance in the spin components at $z>0$. The propagated field is, up to an overall normalisation defined as 
\begin{equation}
    \mathbf{E}_{\mathrm{out}}
    = a \  \mathrm{eLG}^{\ell-1}_{p^{-}}(\bar{r})\hat{\mathbf{e}}_{R}
    +
    b \  \mathrm{eLG}^{\ell+1}_{p^{+}}(\bar{r})\hat{\mathbf{e}}_{L},
    \label{eq:parameterised_eLGs}
\end{equation}
where the field amplitudes in each polarisation component are described by elegant Laguerre--Gaussian modes that have the generic far-field structure \cite{cocotos2025laguerre}
\begin{equation}
    \mathrm{eLG}^{m}_{p}(r,\phi)\propto (r/w_f)^{|m|}\exp(-r^2/w_f^2)L_p^{|m|}(r^2/w_f^2)\exp(im\phi),
    \label{eq:ELG}
\end{equation}

For our output modes, the radial index is
$p^\pm=(|\ell|-|\ell\pm1|)/2$. The different azimuthal
charges lead to distinct radial profiles upon propagation,
converting the initial phase structure into a spatial spin
signature, measured by $S_z=I_R-I_L$, while preserving the total power in each component. This mapping between the input and output field is summarised in Fig. \ref{fig:concept} (c), focusing on the transformation of each polarisation component. For $\ell=1$, the propagated amplitudes take the form
\begin{align}
\left|\mathrm{eLG}_{1/2}^{0}(\rho)\right|
&\propto e^{-\rho^2}
\left|L_{1/2}^{0}(\rho^2)\right|,
\\
\left|\mathrm{eLG}_{-1/2}^{2}(\rho)\right|
&\propto \rho^2 e^{-\rho^2}
\left|L_{-1/2}^{2}(\rho^2)\right|,
\end{align}
for the right and left circular polarisation components respectively where, $\rho=r/w_f$. The right-circular
component therefore has a finite on-axis amplitude, while
the left-circular component vanishes as $\rho^2$, but producing a predominantly right-circular centre and a left-circularly polarised surrounding ring. Setting $\ell=-1$ reverses this arrangement showing the interplay between the topological charges and the observed spin configurations. These contrasting spin signatures define two regions for
information retrieval: an inner circular region, Orbit~1,
and an outer annular region, Orbit~2, shown in Fig.~\ref{fig:concept} (b).

For the two balanced vector symbols ($a=b$, $\ell=\pm1$), the circular components carry equal total powers. We quantify their relative radial spread using the signed intensity second moment 

\begin{equation}
\mathcal{M}_2(z)
=\frac{\langle r^2\rangle_R-\langle r^2\rangle_L}{2}
=-\ell w_0^2\left(\frac{z}{z_R}\right)^2.
\label{eq:radial_spin_moment_law}
\end{equation}
where $\langle r^2\rangle_{R,L}$ are the component mean-square radii and $z_R=kw_0^2/2$. The sign of $\mathcal{M}_2(z)$ identifies the more radially extended component and reverses with the encoded winding, despite equal total powers in the two circular components. This result assumes our input envelope and free paraxial propagation over the full transverse plane; the derivation and finite-collection treatment are given in the appendix.  In this paper we choose a propagation distance of $z = 0.6 z_R $ for our measurements, to achieve a balance between achieving sufficient spin separation and limiting adjacent beam interference in the spatial multiplexing experiments later.

To determine the symbol mapped into the field, we measure the spin content within each region, 
\begin{equation}
    S^{\text{orb}}_z =  \langle \mathbf{E}^{\dagger}_{\mathrm{out}} \   O^{\text{orb}} \otimes \sigma_z \  \mathbf{E}_{\mathrm{out}} \rangle,
    \label{Sz_orb}
\end{equation}
where $\sigma_z$ denotes the spin operator while $O^{\text{orb}}$ is a spatial filter that restricts the measurement to a specific orbital region (central or radial) of the field. The explicit definitions of $O^{\text{orb}}$ for the central and radial regions is provide in the appendix. Further, $\langle \cdot \rangle$ denotes averaging over the selected orbital region.
The corresponding spin value locates the filtered orbit on the pole of the Poincaré sphere. As shown on the right of Fig. \ref{fig:concept}(b), for the case $a=b$ and $\ell=1$, the opposite spin contributions, defining each orbit are located on opposite poles. Going forward, we will use the spin signatures, visualised as projections on the poles of the sphere to distinguish spin radial/orbit to differentiate the spin configurations that are achievable with our chiral beams.

\subsection{Defining the chiral alphabet}

The theory developed in the previous section forms the basis
of our chiral encoding scheme. By varying $a$, $b$ and $\ell$
in \eqref{eq:parameterised}, we construct the six-symbol
alphabet shown in Fig.~\ref{fig:concept}(d) for the loading stage where the topological control parameters are prepared and Fig.~\ref{fig:concept}(e) for the retrieval stage mapping the information onto the spin signatures of the evolved beams.
In this paper, we select $\ell=\pm1$
and restrict $(a,b)$ to $(1,1)$, $(1,0)$ and $(0,1)$ to create a six symbol chiral alphabet. To establish the polarisation control using parameters, $a$ and $b$, we tailor the polarisation components through the Jones matrix
\begin{equation}
    \hat{T}(a,b)=
    \begin{pmatrix}
        a e^{-i\phi} & 0\\
        0 & b e^{i\phi}
    \end{pmatrix},
    \label{eq:diagonal_jones}
\end{equation}
written in the circular polarisation basis and acting on a horizontally polarised input. The settings $\hat{T}(1,0)$ and $\hat{T}(0,1)$ produce right- and left-circularly polarised states, respectively, whereas $\hat{T}(1,1)$ produces a
spatially varying linear polarisation texture. The corresponding tuning parameters and binary labels are
listed in Table~\ref{tab:parameter_combos}, combining each polarisation setting with $\ell=\pm1$ so that the encoded states are,
\begin{align}
    \Psi_1^{\mathrm{in}}
    &= |LG_1(\bar r)|
       \left(
           \hat{\mathbf e}_R
           + e^{2i\phi}\hat{\mathbf e}_L
       \right),\\
    \Psi_2^{\mathrm{in}}
    &= |LG_1(\bar r)|
       \left(
           e^{-2i\phi}\hat{\mathbf e}_R
           + \hat{\mathbf e}_L
       \right),\\
    \Psi_3^{\mathrm{in}}
    &= |LG_1(\bar r)|\hat{\mathbf e}_R,\\
    \Psi_4^{\mathrm{in}}
    &= |LG_1(\bar r)|e^{-2i\phi}\hat{\mathbf e}_R,\\
    \Psi_5^{\mathrm{in}}
    &= |LG_1(\bar r)|e^{2i\phi}\hat{\mathbf e}_L,\\
    \Psi_6^{\mathrm{in}}
    &= |LG_1(\bar r)|\hat{\mathbf e}_L.
\end{align}
Here, $\Psi_{1,2}$ correspond to $\hat{T}(1,1)$,
$\Psi_{3,4}$ to $\hat{T}(1,0)$, and $\Psi_{5,6}$ to
$\hat{T}(0,1)$. Within each pair, the first and second
states correspond to $\ell=+1$ and $\ell=-1$, respectively.

\begin{table}[!h]
    \centering
    \caption{Parameter combinations and binary labels for the loading step using  $\ell$ and $\hat{T}(a,b)$ and retrieval step measured from the orbit dependent spins ($S^{\mathrm{cent.}}_z, S^{\mathrm{rad.}}_z$).}
    \label{tab:parameter_combos}
    \renewcommand{\arraystretch}{1.15}
    \setlength{\tabcolsep}{5pt}
    \begin{ruledtabular}
    \begin{tabular}{ccc|cc}
        \toprule
        State & $\ell$ & $\hat{T}(a,b)$
        & \shortstack{ $S^{\mathrm{orb}}_z$\\(central, radial)}
        & \shortstack{Binary\\label} \\ \hline
        \midrule
        $\Psi_1$ & $+1$ & \multirow{2}{*}{$\hat{T}(1,1)$} & $(+,-)$ & 00  \\
        $\Psi_2$ & $-1$ &                                & $(-,+)$ & 01  \\
        \midrule \hline
        $\Psi_3$ & $+1$ & \multirow{2}{*}{$\hat{T}(1,0)$} & $(+,0)$ & 110 \\
        $\Psi_4$ & $-1$ &                                & $(0,+)$ & 111 \\
        \midrule \hline
        $\Psi_5$ & $+1$ & \multirow{2}{*}{$\hat{T}(0,1)$} & $(0,-)$ & 100 \\
        $\Psi_6$ & $-1$ &                                & $(-,0)$ & 101 \\
        \bottomrule
    \end{tabular}
    \end{ruledtabular}
\end{table}

These fields propagate and acquire new profiles as shown in  Fig. \ref{fig:concept} (e), presenting the intensity, the chiral density ($S_z$) and the orbit dependent spin projection on the Poincaré sphere ($(S^{orb.}_z, S^{rad}_z)$), revealing the spin configurations/signatures associated with each unique field.
Following \eqref{eq:parameterised_eLGs}, these states can be represented as
\begin{align}
    \Psi_1^{\mathrm{out}}
    &= \mathrm{eLG}_{1/2}^{0}\hat{\mathbf e}_R
       + \mathrm{eLG}_{-1/2}^{2}\hat{\mathbf e}_L,\\
    \Psi_2^{\mathrm{out}}
    &= \mathrm{eLG}_{-1/2}^{-2}\hat{\mathbf e}_R
       + \mathrm{eLG}_{1/2}^{0}\hat{\mathbf e}_L,\\
    \Psi_3^{\mathrm{out}}
    &= \mathrm{eLG}_{1/2}^{0}\hat{\mathbf e}_R,\\
    \Psi_4^{\mathrm{out}}
    &= \mathrm{eLG}_{-1/2}^{-2}\hat{\mathbf e}_R,\\
    \Psi_5^{\mathrm{out}}
    &= \mathrm{eLG}_{-1/2}^{2}\hat{\mathbf e}_L,\\
    \Psi_6^{\mathrm{out}}
    &= \mathrm{eLG}_{1/2}^{0}\hat{\mathbf e}_L,
    \label{eq:psi_out states}
\end{align}
where the spatial arguments of the eLG modes are suppressed
for compactness. At the decoder/retriever, each state is identified by its spin content in the central and outer radial regions ($(S^{orb.}_z, S^{rad}_z)$). Using the discrete
readout labels in Table~\ref{tab:parameter_combos}, the vector
states $\Psi_1$ and $\Psi_2$ yield the signatures $(+1,-1)$ and
$(-1,+1)$, respectively. The right-circular states $\Psi_3$ and
$\Psi_4$ yield $(+1,0)$ and $(0,+1)$, while the left-circular
states $\Psi_5$ and $\Psi_6$ yield $(0,-1)$ and $(-1,0)$ as shown on the Poincaré sphere  North and South poles.
These signatures distinguish the six symbols and link each
loading setting ($\ell, \ a, \ b$) to its retrieved binary label. The binary labels are assigned using Huffman prefix coding (see Appendix), allowing concatenated codewords to be parsed unambiguously. 

In this way, the topology induced chiral information loading approach allows us to link the orbit and spin information of our chiral fields  to radial spin distributions that can be digitised. Next, we show how this can be implemented experimentally. 

\section{Experimental setup}
\begin{figure}[h]
    \centering\includegraphics[width = \linewidth]{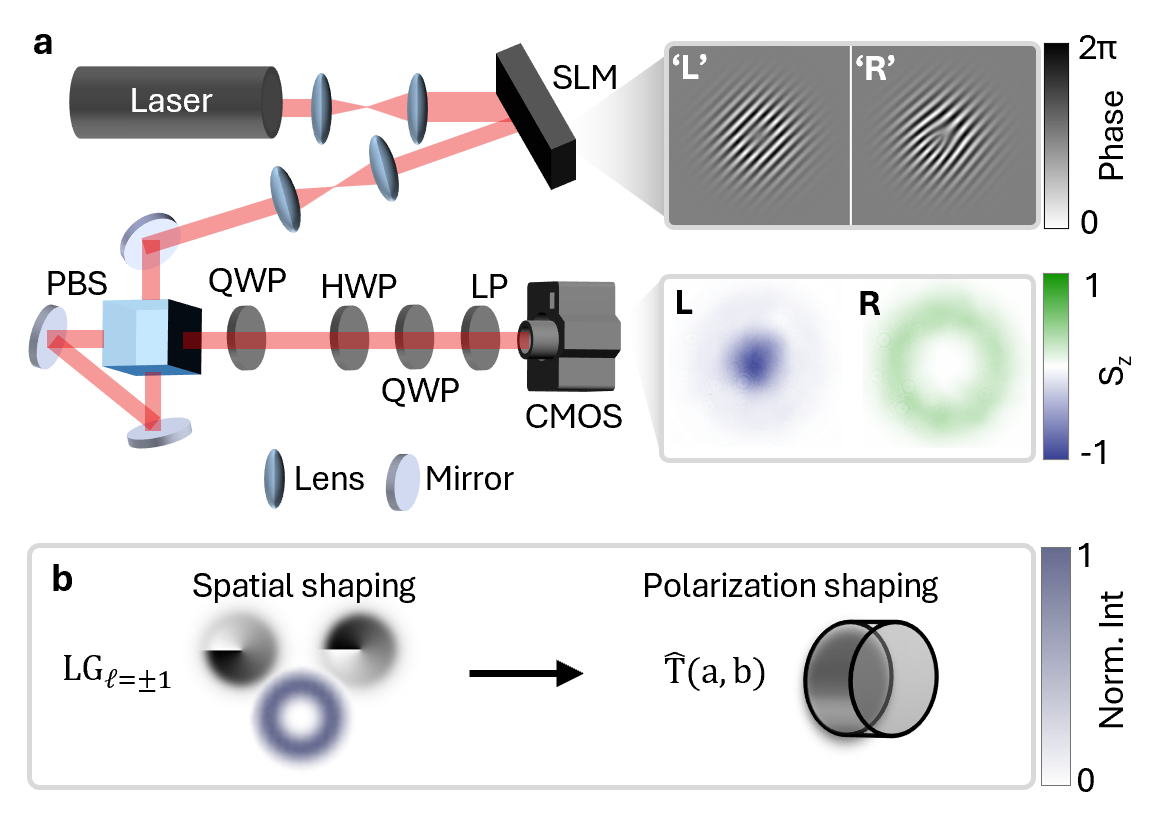}
    \caption{ \textbf{Experimental setup.} \textbf{(a)} A  Helium-Neon laser is expanded to overfill a spatial light modulator (SLM). Separate holograms for preparing the right (R) and left (L) circular polarisation are displayed on each half of the SLM with the holograms shown as inset. These orthogonal components were combined using a Sagnac interferometer and measured on a CCD camera as shown by the inset of $\text{LG}_{\ell=\pm1}$. \textbf{(b)} The SLM and Sagnac interferometer emulates both the spatial and polarisation texturing directly. }
    \label{fig:experiment}
\end{figure}

 \begin{figure*}
    \centering\includegraphics[width =\linewidth]{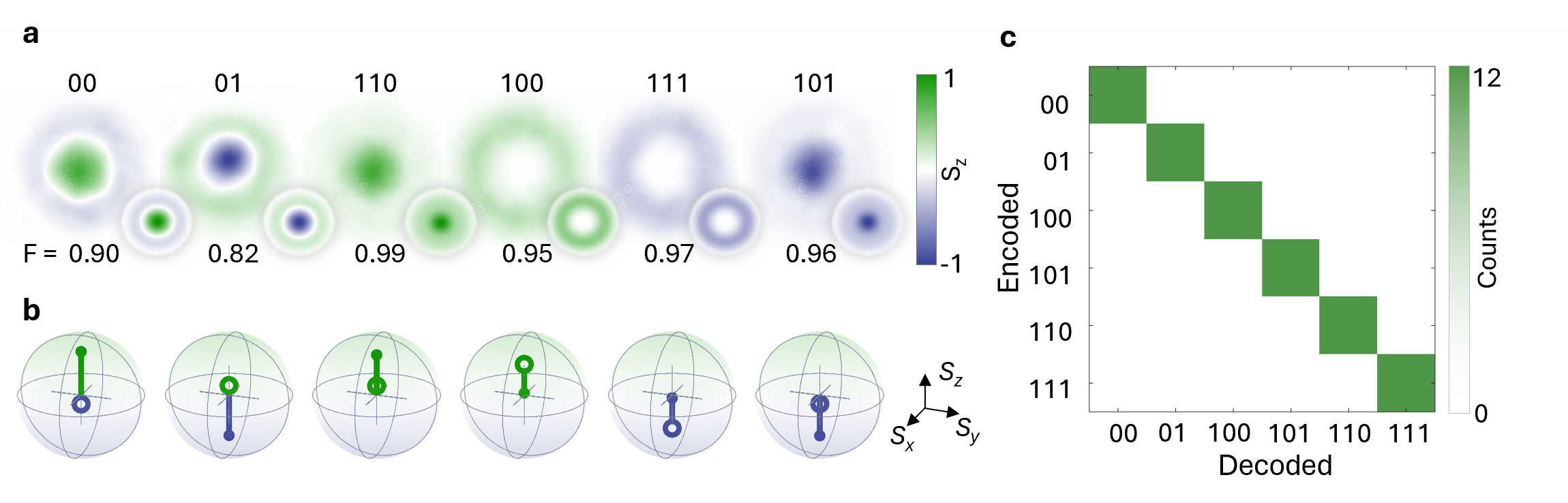}
    \caption{ \textbf{Experimental validation.} \textbf{(a)} Experimentally measured $S_Z$ profiles (main) and simulated profiles (insets) for each symbol, with their average fidelities over 12 realisations displayed below each symbol.  \textbf{(b)} The Poincaré sphere mappings of the measured symbols mapping the orbit dependent spin values ($(S^{orb.}_z, S^{rad}_z)$) on the north or south pole of the Poincaré sphere corresponding to the symbols above each sphere in (a). \textbf{(c)} The experimentally measured crosstalk matrix for the encoded and decoded binary string for each of the six symbol computed over 12 realisations of each symbol. }
    \label{fig:experiment_results}
\end{figure*}

Fig. \ref{fig:experiment} (a) shows the experimental setup used to generate and detect these chiral states. First, we  need to generate the beams in \eqref{eq:psi_out states}.  A 633 nm wavelength HeNe laser was expanded to overfill a spatial light modulator (SLM). The SLM in our system performs both the polarisation control and the OAM control. Our 6 symbols were generated by displaying the phase profile of the eLG field described in  \eqref{eq:ELG} on an SLM. The SLM screen was divided in half with two holograms used to generate two different eLG beams, one for each polarisation, with sample holograms for the $\hat{T}(1,1), l=1$ case shown in inset in Fig. \ref{fig:experiment}(a). The SLM screen was imaged using a 4f imaging system through a Sagnac interferometer which superimposes the two orthogonal polarisations (horizontal and vertical) onto each other. These were then transformed into R and L using a quarter wave plate (QWP). The vector beam's R and L components are propagated for 0.6 of the beams' rayleigh distance after the image plane. This propagation was chosen to allow the spin separation due to the optical hall-effect as described in the previous theory section, while limiting the interference due adjacent beams in the lattice case.

After generation we need to be able to detect the spin of the specified orbital regions $S_{z}^\text{cent}$, $S_{z}^\text{rad}$ as per   \eqref{Sz_orb}. To achieve this a HWP, QWP and LP were used to measure the beams in the required basis to collect R and L polarisation intensity images on the CCD camera.  The two intensity images, \textit{R} and \textit{L},  of the R and L components are combined in post-processing to produce the third stokes parameter image $S_z=R-L$ , as shown in Fig. \ref{fig:experiment} (c), which is used for the decoding. For the lattice case, the holograms on the SLM were spatially multiplexed by programming the relevant beam phase profiles in different spatial locations in a lattice configuration on the SLM in a square lattice geometry with side length $N$, yielding $N \times N$ sites with centres separated by a distance of $4.5w_0$ to maximise the spatially density f information while still avoiding interference due to adjacent lattice elements at the chosen propagation distance of $z = 0.6z_R$. The decoding was done computationally after taking the image data from the CCD camera and applying the appropriate orbital filter digitally. To achieve this an algorithm was designed for the interpretation of the $S_z$ values from the measurement orbital regions of interest.

\section{Results}

\subsection{Loading and retrieval validation}

We prepared our topologically controlled  states $\Psi_j$ ($j =1,2..6$)  using the control parameters $(a, b, \ell)$  and measured them after a distance $z=0.6z_R$ with the results presented in Fig. \ref{fig:experiment_results}(a). The measured profiles closely match the simulated beams which are shown as insets instilling confidence that the correct beams were generated.  We quantify this using the modal fidelity between the ideal simulated and experimental states, which we define as 

\begin{equation}
    F = \frac{
    |\langle S_z^\text{ex} |  S_z^\text{th} \rangle|^2
    }{\langle S_z^\text{th}| S_z^\text{th} \rangle \langle S_z^\text{ex}| S_z^\text{ex} \rangle},
    \label{eq:fidelity3}
\end{equation}

where $S_z^\text{th}$ and $S_z^\text{ex}$ are the simulated theoretical and experimentally measured $S_z$ and normalised profiles of the symbols respectively, and $\langle \cdot \rangle$ is defined as the inner product of the inputs integrated over the space. For all of our symbols, the fidelity is above 0.79, thus establishing the successful  generation of our target chiral alphabet states.

The Poincaré sphere projections mapping the extracted orbit dependent spin configurations $(S^{orb.}_z, S^{rad}_z)$, using the two orbital regions of interest are also plotted in Fig. \ref{fig:experiment_results}(b) matching the theoretical mappings in the concept section. This indicates that the read out accurately measures the orbit dependent spin configurations. Similarly, our chosen decoding method can faithfully retrieve the correct symbols and binary strings in each case as demonstrated in Fig. \ref{fig:experiment_results}(c) which shows a symbol crosstalk matrix for 12 repeated $S_z$ measurements per symbol where the decoding detects the correct symbols with $100\%$ accuracy consistently. The cross talk matrix exhibits a strong diagonal with no symbol crosstalk introduced by the decoding procedure, suggesting that each of these six symbols can not only be used to encode information, but can also be decoded without error using our optical and chosen decoding system. The decoding system correctly maps the $S_z$ images to their corresponding symbol and the accompanying binary string thus proving that our system can reliably load and retrieve binary strings using the proposed scheme. 

\subsection{Spatial Multiplexing}
\begin{figure}
\centering\includegraphics[width = \linewidth]{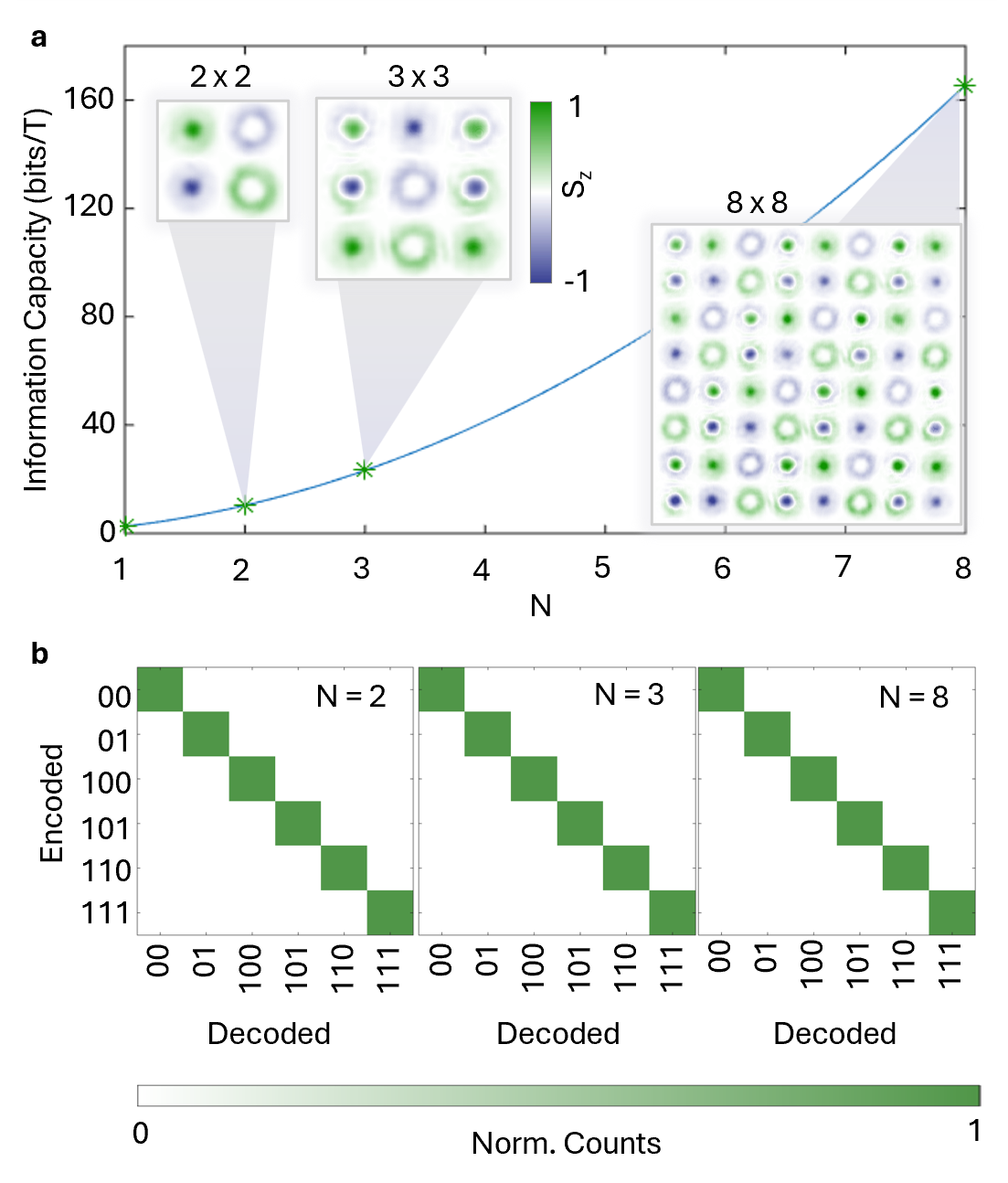}
\caption{ \textbf{Measured information capacity.} \textbf{(a)} The analytical mutual information of a transmission (solid line) plotted against the lattice dimension N. Stars show experimental lattice sizes with corresponding insets showing the experimental $S_z$ results for spatially multiplexed beams in lattices of various sizes.  \textbf{(b)} Crosstalk matrices for the lab retrieval of the lattices in (a).}
\label{fig:multiplexing}
\end{figure}

With this control established for the single-beam system, we now introduce spatial multiplexing to increase the system information capacity. We generated square grids lattice configurations where $N$ is the number of columns and rows of the lattice. For each position in the $N\times N$ lattice, the $R$ and $L$ fields are calculated as in the single beam case, but with the centre now off-set to the relevant spatial location of the beam with the corresponding holograms also updated. The orbit dependent experimental $S_z$ measurements for the $N= 2$, 3 and 8 are shown in the insets in Fig. \ref{fig:multiplexing} (a). We see very close agreement between each of the symbols with the average modal fidelity ($\bar{F}$) quantified as $\bar{F}$ = 0.9318, 0.9450, 0.9308, 0.9065 for $N= 1$, 2, 3 and 8 respectively. To quantify the generation and detection accuracy for different lattice configurations, we prepared and sent each symbol 12 times overall, in different positions for each $N=2$ and 3 lattice grid and for the $N = 8$ case, each symbol was sent 32 times in order to generate enough symbols to fill multiple $8 \times 8$ lattices. This allows us to estimate the configuration of the complete symbol/configuration space ($6^{N^2}$).

\begin{figure*}
\centering\includegraphics[width = 0.9\linewidth]{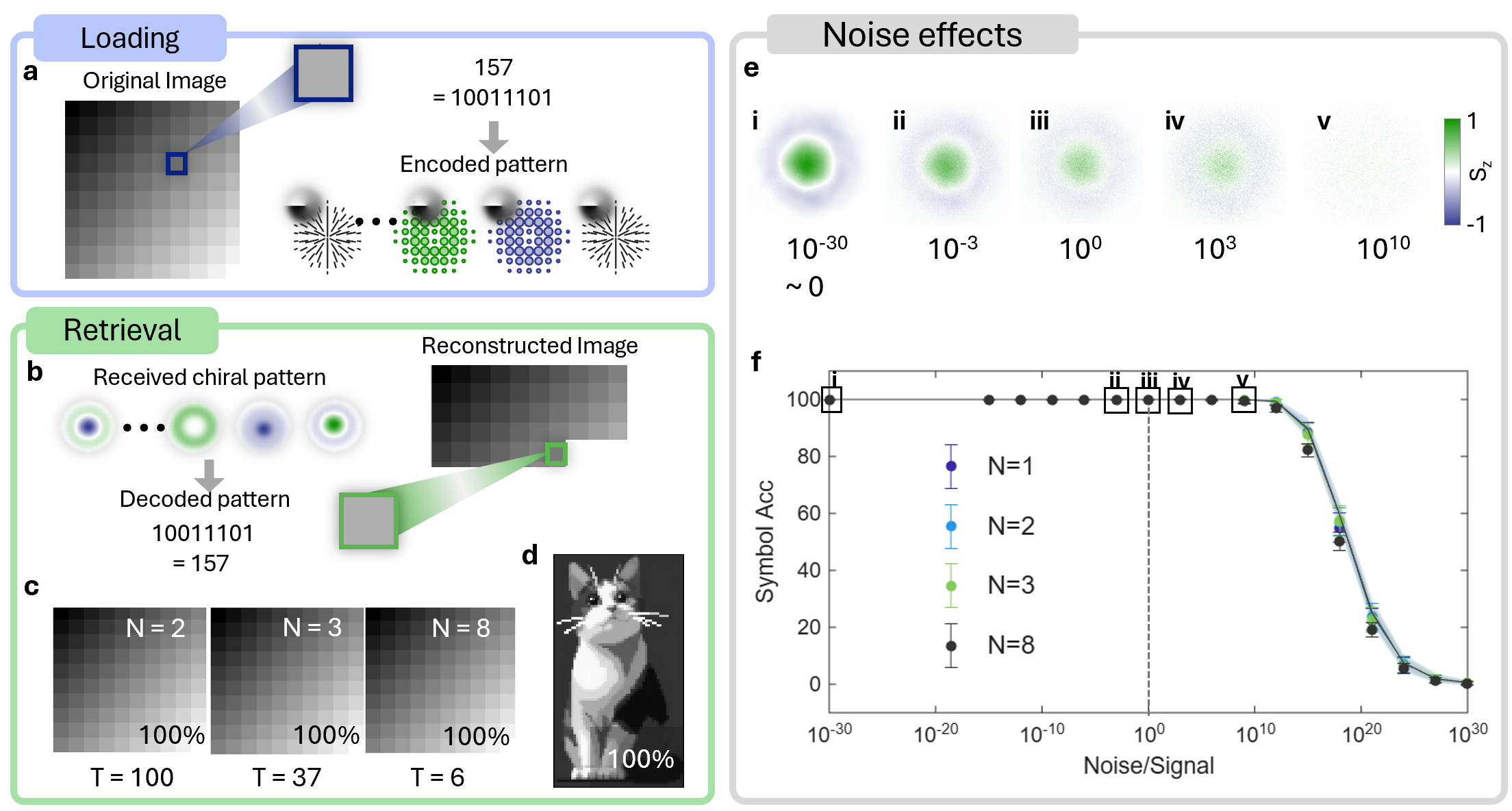}
\caption{\textbf{Experimental information encoding and decoding.} \textbf{(a)} The message sent in the telecommunications experiment is a grayscale $10 \times 10$ pixel image (800 bits), that is sent pixel by pixel. The grayscale value of each pixel is converted to the corresponding binary number, which is then mapped to the beam modulation defined in Fig. \ref{fig:experiment} \textbf{(b)} The $S_z$ images of each transmitted beam is captured and decoded. The decoded short binary strings are concatenated to produce the pixel values for the image, which is reconstructed after receiving the values for each pixel. \textbf{(c)} The $10 \times 10$ pixel image is transmitted using spatial multiplexing for lattice dimensions of $N = 2$, 3 and 8. The reconstructed images, with their accuracy and the number of required transmissions, are given. \textbf{(d)} A much larger message image (41904 bits, 17497 codewords) is transmitted and decoded with 100 percent accuracy using the $8 \times 8$ lattice. \footnote{Image is adapted from PixelLabs, Pixabay under the Pixabay Content License.} \textbf{(e)}(i - v) $S_z$  profiles of the '00' symbols with the shot noise where the noise power to signal power is quoted below the profiles. \textbf{(f)} Plot showing the signal accuracy as the noise power is increased for lattices of dimensions $N= 1$,  2 and 3. The solid line shows the results of simulated symbols with added noise, with the standard deviations shown by the shaded regions. The points with error bars are the experimental $S_z$ images with added noise. The noise levels shown in (e) are outlined by boxes. }
\label{fig:comms_exp}
\end{figure*}

To illustrate the increase in information capacity, the mutual information, a measure of the quantity of possible transferable information for each transmitted lattice, is given in Eq. \ref{eq:mutual_info},. The mutual information is calculated and plotted against the theoretical mutual information in Fig. \ref{fig:multiplexing} (d). The mutual information is given by
\begin{equation}
    I_N = C_N + F_D \log_2(F_D) + (1-F_D)\log_2 \left( \frac{1-F_D}{d-1} \right)
\label{eq:mutual_info}
\end{equation}
where $C_N$ is the theoretical information capacity of each lattice transmission given by
\begin{equation}
    C_N = \log_2(d) =\log_2(6^{N^2}) \approx 2.59 N^2
    \label{eq:C_N}
\end{equation}
and $F_D$ is the accuracy associated with detecting the correct symbol from the $S_z$ measurements, and $d = 6^{N^2}$ is the number of dimensions used to load information. The mutual information here is equivalent to the channel capacity used in telecommunications.

We verify the accuracy of the information loading and retrieval scheme when the spatial multiplexing is introduced by examining the crosstalk matrices given by the binary mappings. The crosstalk matrices display a strong diagonal and no symbol crosstalk, indicating the continued accuracy of the decoding algorithm in the case of the lattices. These results showcase the information scalability without decreasing accuracy.

\subsection{Data transfer application and detector noise}

While we believe our chiral encoding is particularly suited to sensing applications, here we demonstrate its utility for loading, storing and retrieving information to demonstrate the digitisation of chiral information in light. In sensing, we envisage using the field’s topological degrees of freedom as a probe, with the states emerging from interactions with chiral matter providing the readout. As a proof of principle, we demonstrate the loading and retrieval of data using our system but merely as to showcase the readout mechanism. The encoding and decoding procedure are outlined in Fig. \ref{fig:comms_exp}(a-b). We begin with some information we wish to send, such as the 800-bit grayscale image in Fig. \ref{fig:comms_exp} (a). For image data, the data is sent pixel by pixel. The grayscale colour value for each pixel is taken and converted to the equivalent binary number representation.  So we begin by taking the gray value at a single pixel shown by the zoomed in pixel,  here [157], and convert it to its binary representation [10011101].

Next this string is partitioned according to the short binary strings (codewords) associated with our symbols shown in Fig. \ref{fig:concept}(c-d) and the chiral states required to transmit the  information are determined.  This forms a total of 3-4 codewords or chiral states for one pixel and 333 total chiral states for the $10 \times 10$ pixel example image shown.  Once the chiral states have been determined, the relevant holograms are displayed on the SLM. The data symbols can be transmitted either sequentially or spatially multiplexed in a lattice. Following propagation and measurement of $S_z$ at the camera, the decoder can extract the orbital spin configurations (see appendix for details) allowing each of the symbols and codewords to be identified. The binary codewords attributed to each decoded symbol can be concatenated to reconstruct the binary string for each pixel. The binary number for each pixel can be transformed into the grayscale color value. Finally, by reassembling the pixels at the decoder, the transmitted grayscale image can be reconstructed as shown on the far right of Fig.~\ref{fig:comms_exp}(b). 

Figure~\ref{fig:comms_exp}(b) shows the experimental result for our application of this method in the series case where we send the symbols sequentially, with no spatial multiplexing. Clearly the sent and received images are closely matching visually, indicating the success of both our encoding and decoding scheme. To quantify this, we measure the symbol accuracy which is 100 percent. The same is true for the lattice case which we show for the $2 \times 2$, $3 \times 3$ and $8 \times 8$ lattice case in Fig.~\ref{fig:comms_exp}(c).  To show the comparative advantage of employing these lattices and spatial multiplexing, we explicitly compare number of transmissions required (T) to send the same amount of data, because the same image is being transmitted,  for increasing values of lattice dimension N in the labels below the reconstructed images in Fig. \ref{fig:comms_exp}(c). We observe that this decreases exponentially, as would be expected due to the information capacity of each transmission increasing exponentially, which is consistent with the mutual information scaling trend observed in Fig. \ref{fig:multiplexing}.  We then send a much larger message of 41904 bits, a more detailed image of a cat, with the 8x8 lattice encoding, which is again reconstructed with 100 percent accuracy as shown in Fig. \ref{fig:comms_exp}(d). This takes 267 transmissions with the 8x8 lattice, whereas it would take 17088 transmissions without any multiplexing. 


In order to explore where our information retrieval scheme breaks down, we artificially introduce Poisson noise. Common additive noise in the RCP and LCP, like Gaussian or isotropic noise, would be eliminated due to the differential measurement introduced by $S_z$ ($S_z = I_R  - I_L) $. However, Poisson noise, introduced by the laser source and the individual photo-detectors in the camera pixels, occurs independently and would not be eliminated. 
The signal to noise ratio (SNR) for Poisson noise used here is approximately related to the signal intensity by 
\begin{equation}
    \text{SNR}_{\text{poisson}}  \approx \sqrt{\langle I \rangle},
    \label{eq: SNR}
\end{equation}
where $\langle I \rangle$ is the average intensity of the images from the CCD camera. The full derivation and explanation of the noise application and SNR control is in the appendix. The SNR is therefore controlled by controlling the signal intensity. 

In Fig. \ref{fig:comms_exp}(e) we show a selection of the noisy $S_z$ profiles tested, with decreasing SNR from right to left (i-v), or equivalently, increasing noise to signal power,
\begin{equation}
    \text{Noise/Signal} = \text{SNR}_{\text{poisson}}^{-1} \approx \frac{1}{ \sqrt{\langle I \rangle}}.
    \label{eq: NSR}
\end{equation} 

The symbol detection accuracy for increasing Poisson noise is plotted in Fig. \ref{fig:comms_exp}(f). 
The accuracy for all cases remains above 98 percent until the noise to signal power ratio reaches $~10^{20}$, at which point the mean signal intensity, as defined in the appendix, is below $10^{-40}$ W/m\textsuperscript{2}.The noise to signal power ratios range from $10^{-30}$ to $10^{30}$. The point where the signal and noise power are equal ($10^0$) is marked on the graph. Noise is added to both experimental and simulated $S_z$ profiles, and then tested for each lattice dimension. In general, the experimental results show agreement with the simulated results, lying within one standard deviation of the  simulated results in most cases.  In practice, assuming that all additive noise is removed by the differential measurement, the optical power of the signal would fall below the noise floor of the camera at the Noise/Signal = $10^-3$ point (assuming a camera read noise of $< 4 e^- $ RMS as was used in this experiment). However we have not included the limit imposed by the noise floor in this analysis. 


\section{Discussion and Conclusion}

We have demonstrated a protocol for encoding and retrieving information using the topological and chiral properties of light. By exploiting the spin Hall effect and orbit dependent redistribution of light, we map information encoded in the phase and polarisation structures of scalar and vector beams onto spatially separated, detectable spin components, analogous to the lateral separation of electrons in the electronic spin Hall effect. The resulting readout takes the form of an orbit-dependent spin signal that can be detected with a pixel sensitive detector or sensor that can integrate light within a given region. Using this effect, we introduced a six-symbol chiral alphabet for multilevel encoding and decoding and demonstrated its scalability through multiplexing. Retrieval requires only polarisation detection, providing a route to digitising information encoded in the chiral features of light. The signed radial second moment provides a quantitative link between the encoded winding and the radial redistribution of circular polarisation. It can be evaluated directly from the same circular-polarisation intensity images used for symbol retrieval, providing an additional experimental test of the underlying propagation mechanism further highlighting the spin-hall effect mechanism that drives the physical separation. Although our proof-of-principle demonstration uses images to illustrate information loading and retrieval, we envisage broader applications in sensing and labelling chiral structures, where their optical signatures can be mapped onto discrete digital outputs for further processing. Further, our noise analysis was limited to Poisson noise which only include source and detector response fluctuations as noise and therefore only reflects the sensitivity of the decoding scheme given detector/source noise. More extensive tests would require evaluations of noise that rotates the polarisation or perturbs the underlying spatial patterns. 

The eLG beams used here are not eigenmodes of free space, and therefore may be less stable than LGs in long-distance free space propagation. Additionally, the beam profiles that are annular have a lower intensity than the beams with the central bright spot, due to the same total power being spread over a larger spatial region. This could lead to some symbols relying on the annular beam profile to be less robust to noise than the symbols without it. This scheme would make practical sense where having a smaller number of control knobs needed to produce the spatial spin separation outweighs the stability in free space. Near-field communications could be such an application. 

The camera and SLM present significant time and complexity constraints to the encoding/decoding system if this scheme would be used for high speed data transfer. As mentioned above, a q-plate and spiral-phase plate, or various metasurfaces could replace the spatial and polaristion shaping operations performed by the SLM. If there is an integrator detector system that can do the $S_z^{Orb}$ measurement, this would be a great replacement for the camera.  The current system uses a variable-length code and as such contains the advantages of data compression with the disadvantages of avalanche bit-errors. However, there is extensive literature on code generation variations to mitigate errors and to make the best use of data compression capabilities \cite{Ma2026Block}.

A prospective sensing application is the extraction of spatial chiral features from samples containing structures of opposite handedness. Spatially resolved optical-activity imaging has demonstrated that local chiral contrast can be lost through ensemble averaging~~\cite{buchner2025wide}. Opposite optical chirality textures with equal total intensity could probe the correlation of a sample’s calibrated local chiral response with a structured illumination map, even when its net signed response vanishes under uniform illumination. Moreover, because the beams studied here are commonly used for optical trapping~\cite{yang2021optical} under nonparaxial conditions, our encoding and decoding scheme could be extended to probe chiral light–matter interactions involving spin and orbital degrees of freedom within these regimes too. This would provide a route to information processing in the nonparaxial regime and enable quantitative, controlled studies of these systems using information-theoretic tools, including entropy measures, alongside suitable order parameters. 

Our results also offer a paraxial framework for understanding certain spin–orbit effects previously observed in nonparaxial fields, helping to distinguish contributions arising from the beam structure from those associated with nonparaxial propagation~\cite{bliokh2015spin, forbes2026vortex}. Finally we emphasise that our ability to control spin reversal and separation offer mechanisms for controlling light through free-space propagation, reducing the need for complex light–matter interactions. By using the field’s topology as a control parameter, these effects could enable programmable manipulation of spin distributions and provide a route towards constructing optical gates and operators acting on spin lattices.
Thus, by connecting wavefront and polarisation preparation, this work opens a route to integrating structured illumination, chiral optical sensing, and digital information processing.


%

\begin{acknowledgments}
J.E. would like to thank J.R. Jandrell for the insightful discussions. J.E. would like to acknowledge funding from the Oppenheimer Memorial Trust. I.N. acknowledges support from the South African Quantum Technology Initiative (SAQuTi). I.N. and A.D. gratefully acknowledge funding from the National Research Foundation (NRF) and the Rental Pool Programme (RPP) of South Africa.
\end{acknowledgments}

\section*{Author Declarations}
\subsection*{Conflicts of Interest}
The authors has have no conflicts to disclose.
\subsection*{Author Contributions}
\textbf{Jenna Epstein:}  Investigation (lead); Data Curation (lead); Formal Analysis (lead); Methodology (lead); Writing - original draft (equal); Writing - review and editing (supporting); Conceptualisation (supporting); Visualisation (equal).
\textbf{Kelsey Everts:} Writing - original draft (equal); Visualisation (equal); Writing - Review and Editing (equal).
\textbf{Angela Dudley:} Writing - Review and Editing (supporting).
\textbf{Kayn Forbes:} Conceptualisation (supporting); Writing - original draft (equal); Formal Analysis (supporting); Writing - Review and Editing (equal).
\textbf{Andrew Forbes:} Writing - Review and Editing (supporting); Resources and Funding (lead).
\textbf{Isaac Nape:} Conceptualisation (lead); Supervision (lead); Formal Analysis (supporting) Writing - original draft (equal); Writing - review and editing (equal); Visualisation (equal).

\section*{Data Availability Statement}
The data that support the findings of this study are available from the corresponding author upon reasonable request

\appendix
\section{}
\subsection{Component dependent topological index}
The derivation for the pancharatnam phase as shown in equation \ref{eq:PT_phase}, is presented below. In order to find the topological index, or Pancharatnam phase, the general optical field should be compared to a reference field where the phase is zero.
Equation \ref{eq:parameterised} is repeated below for convenience, and re-written in vector form.
\begin{equation}
    E(\phi) =  e^{i\ell\phi}|LG_\ell|(ae^{-i\phi}\hat{e_R}+be^{i\phi}\hat{e_L}) = e^{i\ell\phi}|LG_\ell|\begin{pmatrix}
        ae^{-i\phi}\\
        be^{i\phi}
    \end{pmatrix}
\end{equation}
Substituting $\phi = 0$, we get
\begin{equation}
    E(0) =  |LG_\ell|(a\hat{e_R}+b\hat{e_L}) = |LG_\ell|\begin{pmatrix}
        a\\
        b
    \end{pmatrix}
\end{equation}

The inner product of the optical field with no phase, $E(0)$ and the optical field with some phase,$E(\phi)$, can therefore be given as
\begin{align}
    E^\dagger(0)E(\phi) &=  e^{i\ell\phi}|LG_\ell|^2\begin{pmatrix}
        a & b
    \end{pmatrix}\begin{pmatrix}
        ae^{-i\phi}\\
        be^{i\phi}
    \end{pmatrix}\\
    &= e^{i\ell\phi}|LG_\ell|^2(a^2e^{-i\phi}+
        b^2e^{i\phi})\\
    &=e^{i\ell\phi}|LG_\ell|^2((a^2+b^2)\text{cos}(\phi)-i(a^2-b^2)\text{sin}(\phi))\\
    &=e^{i\ell\phi}|LG_\ell|^2(\text{cos}(\phi)-i\langle \sigma_z \rangle \text{sin}(\phi))
\end{align}


Finally, to extract the Pancharatnam phase, we take the argument of the previous inner product.
\begin{align}
    \Phi_\ell(\phi) &= \text{arg}[ E^\dagger(0)E(\phi)] 
    = \ell \phi +\text{arg}[\text{cos}(\phi)-i\langle \sigma_z \rangle \text{sin}(\phi)]
\end{align}

\subsection{Second moment waist derivation}
 To quantify how far the right- and left-circularly polarised components spread relative to one another, we introduce a signed radial intensity second moment and we define
\begin{equation}
\mathcal{M}_2(z)
=
\frac{\int r^2[I_R(\mathbf{r},z)-I_L(\mathbf{r},z)]\,d^2r}
     {\int [I_R(\mathbf{r},z)+I_L(\mathbf{r},z)]\,d^2r}
=
\frac{\langle r^2\rangle_R-\langle r^2\rangle_L}{2},
\label{eq:radial_spin_moment}
\end{equation}
for equally weighted spin componets ($a=b$), where $\langle r^2\rangle_h=\int r^2 I_h\,d^2r/\int I_h\,d^2r$ is the intensity-weighted average of the squared distance from the beam axis for circular component $h=R,L$. Its square root, $\sqrt{\langle r^2\rangle_h}$, is the root-mean-square (rms) radius of that component. The sign of $\mathcal{M}_2$ identifies which circular component has the larger mean-square radius, while its magnitude quantifies the difference in their radial spread.

Applying standard paraxial second-moment propagation
\cite{belanger1991,vallone2016} to the common input envelope
$f(r)$ and component charges $m_R=\ell-1$ and $m_L=\ell+1$
gives
\begin{equation}
\langle r^2\rangle_L-\langle r^2\rangle_R
=
\frac{4\ell z^2}{k^2}
\frac{\int r^{-2}|f(r)|^2\,d^2r}
     {\int |f(r)|^2\,d^2r}.
\label{eq:component_radius_difference}
\end{equation}
The common initial radius, radial phase and radial-gradient
contributions cancel in this difference. For the input envelope
$f(r)\propto r\exp(-r^2/w_0^2)$ used here,
$\langle r^{-2}\rangle_f=2/w_0^2$, yielding
\begin{equation}
\mathcal{M}_2(z)
=
-\ell w_0^2\left(\frac{z}{z_R}\right)^2,
\qquad z_R=\frac{kw_0^2}{2}.
\label{eq:radial_spin_moment_law}
\end{equation}
The moment therefore reverses sign with the encoded winding,
quantifying radial spin redistribution even though the integrated
circular-polarisation imbalance remains zero. These exact analytical relations assume free paraxial propagation and integration over the full transverse beam; finite aperture truncates the recorded intensity distributions in the experiment which simply requires evaluating $\mathcal{M}_2$ in Eq.~\ref{eq:radial_spin_moment} over the same collection
region.

\subsection{Orbital spin component extraction}

The orbital spin components are extracted by finding the centre of the beam by inspection of the camera images, then applying the radial apertures the $S_z$ profiles.

The radial aperture for the central region, orbit 1, is defined as
\begin{equation}
    O^{Orb}_{1}(\bar{r}) = \begin{cases}
        1, & \bar{r}<r_1,\\
        0, & \bar{r}>r_1
    \end{cases},
\end{equation}
and the radial aperture for the radial region, orbit 2, is defined as
\begin{equation}
    O^{Orb}_2(\bar{r}) = \begin{cases}
        1, & r_{2,\text{min}}<\bar{r}<r_{2,\text{max}},\\
        0, & \text{otherwise}
    \end{cases}.
\end{equation}
The radial bounds $r_1$,$r_{2,\text{min}}$, and $r_{2,\text{max}}$ were selected by inspection but can be verified by the analytical derivation in the previous section.
 
\subsection{Mapping orbit dependent spins to binary code words}
A simple set of binary strings (codewords) is generated using a binary tree that follows Huffman prefix encoding \cite{pigeon2003huffman,huffman1952method}. The branches of the binary tree are related to the physical properties of the symbols for sake of simplicity. This binary tree with the related physical properties of each symbol is shown below in Figure \ref{fig:huffman}.
\begin{figure} [!h]
    \centering
    \includegraphics[width=1\linewidth]{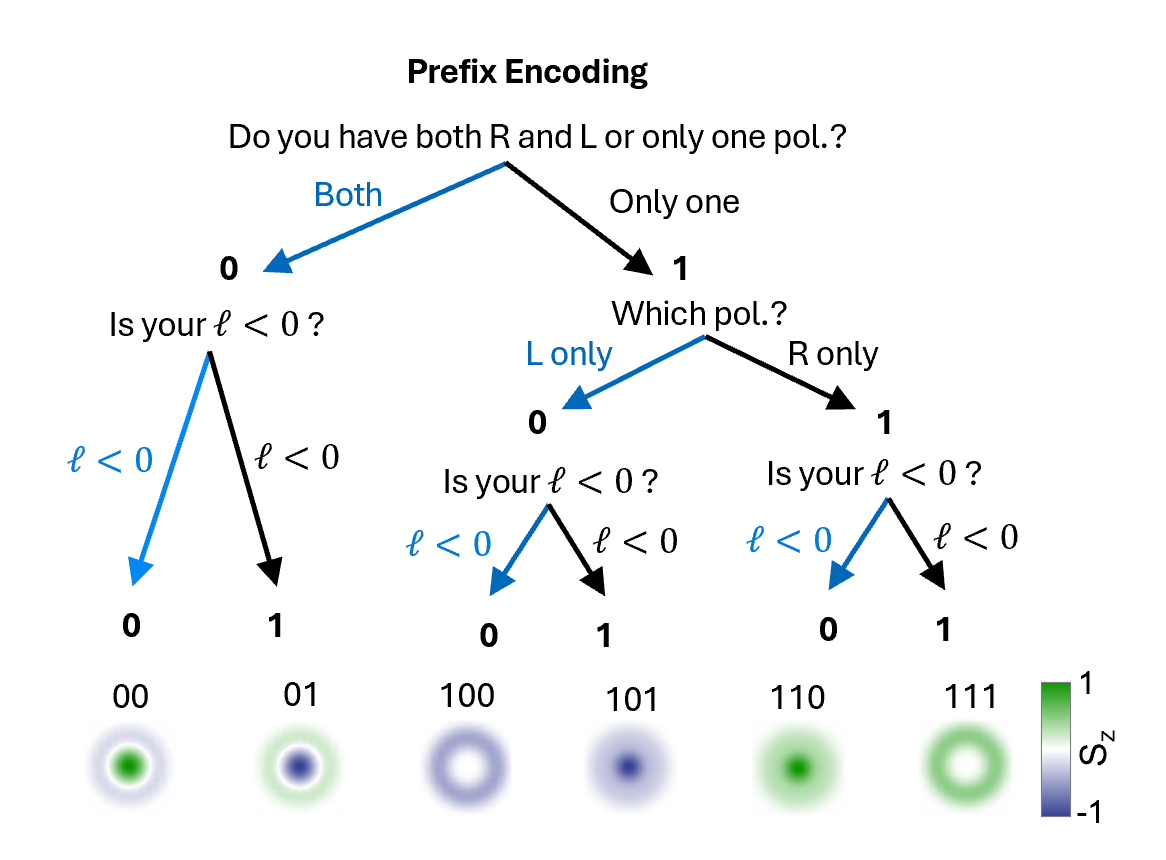}
    \caption{Prefix encoding mapping for chiral symbols}
    \label{fig:huffman}
\end{figure}

\subsection{The calculation of Signal to Noise ratio (SNR)}
The purpose of this section is to provide a derivation of the SNR used to to test the information decoding system in this paper. This section also provides an explanation of the protocol used to apply noise to the images in the noise tests.
Realistically, Poisson (shot) noise would affect the RCP and LCP images from the CCD camera. This means that each pixel will obey a Poisson distribution, 
\begin{equation}
    \text{Pr}(k) = \frac{\mu^{k}e^{-\mu}}{k!},
\end{equation}
where $k$ is the optical intensity measured at the pixel $I_\text{pix}$, and $\mu$ is the mean pixel value. For a Poisson distribution, the variance $\sigma^2$ is equal to the mean $\mu = \sigma^2$. We conflate $k$ with the digital pixel value stored for the image for simplicity. Therefore we can write the pixels values $I_\text{pix}$ as random variables that follow the distribution $\text{Poiss}(\mu_\text{pix})$:
\begin{equation}
    I_{\text{pix}}^{R(L)} \sim \text{Poiss}( \mu_\text{pix}^{R(L)}).
\end{equation}

We define our signal power as the maximum symbol power over all six symbols
\begin{equation}
P_{\text{signal}} = \text{max}(\{P_{\text{symbols}}\})
\end{equation}
We define the total power of a symbol as the sum of the power of the RCP and LCP components,
\begin{equation}
    P_{\text{symbol}} = P_{\text{symbol}}^{R}+P_{\text{symbol}}^{L},
\end{equation}
where the power of the RCP and LCP components is the sum of the intensity images over all of the pixels in each image
\begin{equation}
    P_{\text{symbol}}^{R(L)} = \Sigma I_\text{pix}^{R(L)}.
\end{equation}

The sum of independent random variables that obey a Poisson distribution is itself a random variable that obeys a Poisson distribution \cite{wiley2005poisson}. Therefore the random variable description of the RCP and LCP components of a symbol is
\begin{equation}
    P_{\text{symbol}}^{R(L)} \sim \text{Poiss}(\Sigma_\text{pix} \mu_\text{pix}^{R(L)}),
\end{equation}
with 
\begin{equation}
    \mu_\text{image}^{R(L)} =\Sigma_\text{pix} \mu_\text{pix}^{R(L)}.
\end{equation}

Using the same logic, the total power of a symbol could be represented as the random variable
\begin{equation}
    P_{\text{symbol}} \sim \text{Poiss}(\mu_\text{image}^{R} +  \mu_\text{image}^{L}),
\end{equation}
\begin{equation}
    \mu_\text{symbol} =\mu_\text{image}^{R} +  \mu_\text{image}^{L}.
\end{equation}
Finally, the signal power can be represented as the random variable
\begin{equation}
    P_{\text{signal}} \sim \text{Poiss}(\text{max}(\{\mu_{\text{symbols}}\})),
\end{equation}

\begin{equation}
    \mu_\text{signal} =\text{max}(\{\mu_{\text{symbols}}\}).
\end{equation}
Signal to noise ratio (SNR) for Poisson noise is given by
\begin{equation}
    \text{SNR} = \frac{\mu_\text{signal}}{\sigma_\text{signal}} = \frac{\mu}{\sqrt{\mu}} = \sqrt{\mu}.
\end{equation}

In order to control the SNR, the signal intensity is controlled.
\begin{align}
    \text{SNR} &= \sqrt{\mu_\text{signal} }\\&=\sqrt{\text{max}(\{\mu_{\text{symbols}}}\})\\
    &=\sqrt{\text{max}(\{\mu_\text{image}^{R} +  \mu_\text{image}^{L}\})}\\
    &=\sqrt{\text{max}(\{\Sigma_\text{pix} \mu_\text{pix,symbols}^{R} + \Sigma_\text{pix} \mu_\text{pix,symbols}^{L}\})}.\\
\end{align}
 The RCP and LCP images are normalised by the signal mean and then multiplied by a scaling factor to produce the range of SNR values tested in this paper.

\section*{References}
\bibliography{sample.bib}

\end{document}